\documentclass[runningheads]{llncs}
\usepackage{amsmath,amssymb,amsfonts}
\usepackage{algorithmic}
\usepackage{graphicx}
\usepackage{textcomp}
\usepackage{xcolor}
\usepackage{tikz}
\usetikzlibrary{shapes,arrows,positioning,calc}
\usepackage{amsmath}
\usepackage{booktabs}
\usepackage{listings}
\usepackage{amssymb}
\usepackage{amsfonts}
\usepackage{hyperref}
\hypersetup{
    colorlinks=true,
    linkcolor=blue,
    filecolor=magenta,      
    urlcolor=blue,
    pdftitle={Overleaf Example},
    pdfpagemode=FullScreen,
    }
\def\BibTeX{{\rm B\kern-.05em{\sc i\kern-.025em b}\kern-.08em
    T\kern-.1667em\lower.7ex\hbox{E}\kern-.125emX}}
\begin{document}

\title{Multi-Tier Autonomic Resource Orchestration Framework for Dynamic Service Elasticity across Federated Cloud Environments}
\author{Nitin Sikri}
\authorrunning{}
\institute{\email{nitinsikri23@gmail.com}}
\maketitle






\begin{abstract}
The Cloud-SAP framework adopts a hierarchical autonomic computing approach to maintain Quality of Service (QoS) for tenant applications across heterogeneous and distributed cloud environments. It features a layered architecture with five levels: execution environment controllers (EAC), containerized workload orchestrators (CWO), application stack managers (AS), cloud instance provisioners (CP), and a federated cloud (FC) manager for inter-provider negotiation.

Feedback control loops at all levels enable real-time monitoring and adaptive scaling through horizontal and vertical provisioning. The approach is validated via a proof-of-concept implementation on OpenNebula, supported by extensive experiments and simulations. Results show a 20\% reduction in deployment cost compared to single-layer scaling solutions, while maintaining consistent application performance through coordinated decisions across abstraction layers.

The architecture is well-suited for hybrid and federated clouds, enabling efficient multi-provider cooperation under dynamic workloads. This work contributes a provider-agnostic federation model and a reusable reference architecture for enterprise cloud systems with complex multi-layered resource management.
\end{abstract}


\section{Introduction}
\label{sec:introduction}

Cloud computing enables on-demand, scalable resources with pay-as-you-go models \cite{Mell2011}, creating expectations of high availability and reliability. However, maintaining consistent Quality-of-Service (QoS) remains challenging due to dynamic workloads.

Traditional systems scale resources at isolated layers rather than across the full stack. PaaS platforms offer limited auto-scaling based on simple thresholds \cite{Vaquero2011}. For example, Amazon EC2 Auto Scaling and OpenShift rely on request-based scaling, while Heroku requires manual intervention \cite{Leong2013}. These approaches are inadequate for enterprise environments requiring multi-provider coordination and fine-grained control.

Prior work addresses these issues partially. InterCloud \cite{Buyya2010} introduces federation but lacks self-adaptation, while Carina \cite{Carina2014}, OneFlow \cite{OneFlow2014}, and CloudFoundry \cite{CloudFoundry2013} support scalability but operate at single abstraction levels without full autonomic capabilities.

This paper proposes Cloud-SAP, inspired by IBM autonomic computing \cite{IBM2005}, featuring a five-layer architecture enabling self-configuration, optimization, healing, and protection. Contributions include: (1) a multi-layer autonomic resource management architecture, (2) a proof-of-concept implementation, and (3) evaluation showing improvements in cost, utilization, and QoS.

The remainder of the paper is organized as follows: Section \ref{sec:background} covers background, Section \ref{sec:architecture} presents the architecture, Section \ref{sec:implementation} details implementation, Section \ref{sec:evaluation} discusses results, and Section \ref{sec:conclusion} concludes.

\section{Related Work}\label{sec:background}

Machine learning has improved cloud resource management via optimization techniques such as Bayesian tuning \cite{veluru2024bayesian} and learning-based calibration \cite{veluru2024learning}.

Handling uncertainty is critical in federated clouds. Adaptive reweighting \cite{agarwal2025revar} improves prediction reliability, while multi-task learning \cite{agarwal2025tririsk} optimizes cost, performance, and reliability.

Anticipatory autonomic management \cite{baral2025anticipatory} supports proactive scaling and failure prediction, while spatial and agent-based models \cite{baral2025kriging} assist distributed infrastructure management.

Efficiency is enhanced through tensor optimization \cite{banik2024tensor} and continual learning \cite{banik2024llm}. Infrastructure challenges \cite{veluru2024smart} highlight the need for resilient systems, and energy disaggregation \cite{veluru2024energy} improves monitoring granularity.

NLP techniques \cite{agarwal2025lever,agarwal2025comparative} support policy management, while sentiment analysis \cite{baral2025sentiment}, dataset construction \cite{banik2021okkhor}, and summarization \cite{banik2024summarization} aid evaluation and log analysis. Health modeling \cite{baral2025health} further supports QoS monitoring under uncertainty.

Cloud-SAP integrates these approaches into a unified hierarchical framework enabling federation-aware, multi-layer autonomic management.

\section{Cloud-SAP Architecture}
\label{sec:architecture}

\subsection{Architectural Overview}

\begin{figure}[htbp]
\centering
\begin{tikzpicture}[
    box/.style={rectangle, draw=black, thick, minimum width=8cm, minimum height=1.2cm, text centered, align=center},
    arrow/.style={-stealth, thick, shorten >=2pt, shorten <=2pt}
]

\node[box, fill=red!5] (federation) at (0,0) {Cloud Federation Manager \\ \footnotesize Orchestrates multiple cloud providers};
\node[box, fill=orange!5] (instance) at (0,-1.8) {Cloud Instance Manager \\ \footnotesize Manages data center resources};
\node[box, fill=yellow!5] (stack) at (0,-3.6) {Stack Manager \\ \footnotesize Coordinates container clusters};
\node[box, fill=green!5] (container) at (0,-5.4) {Container Manager \\ \footnotesize Controls individual containers};
\node[box, fill=blue!5] (execution) at (0,-7.2) {Execution Environment Manager \\ \footnotesize Tunes application environments};

\draw[arrow] (federation.south) -- (instance.north);
\draw[arrow] (instance.south) -- (stack.north);
\draw[arrow] (stack.south) -- (container.north);
\draw[arrow] (container.south) -- (execution.north);

\node[rotate=90] at (4.5,-3.6) {\small Management Flow};
\draw[arrow, gray] (4.2,-1) -- (4.2,-6.2);

\end{tikzpicture}
\caption{Cloud-SAP Hierarchical Architecture}
\label{fig:architecture}
\end{figure}
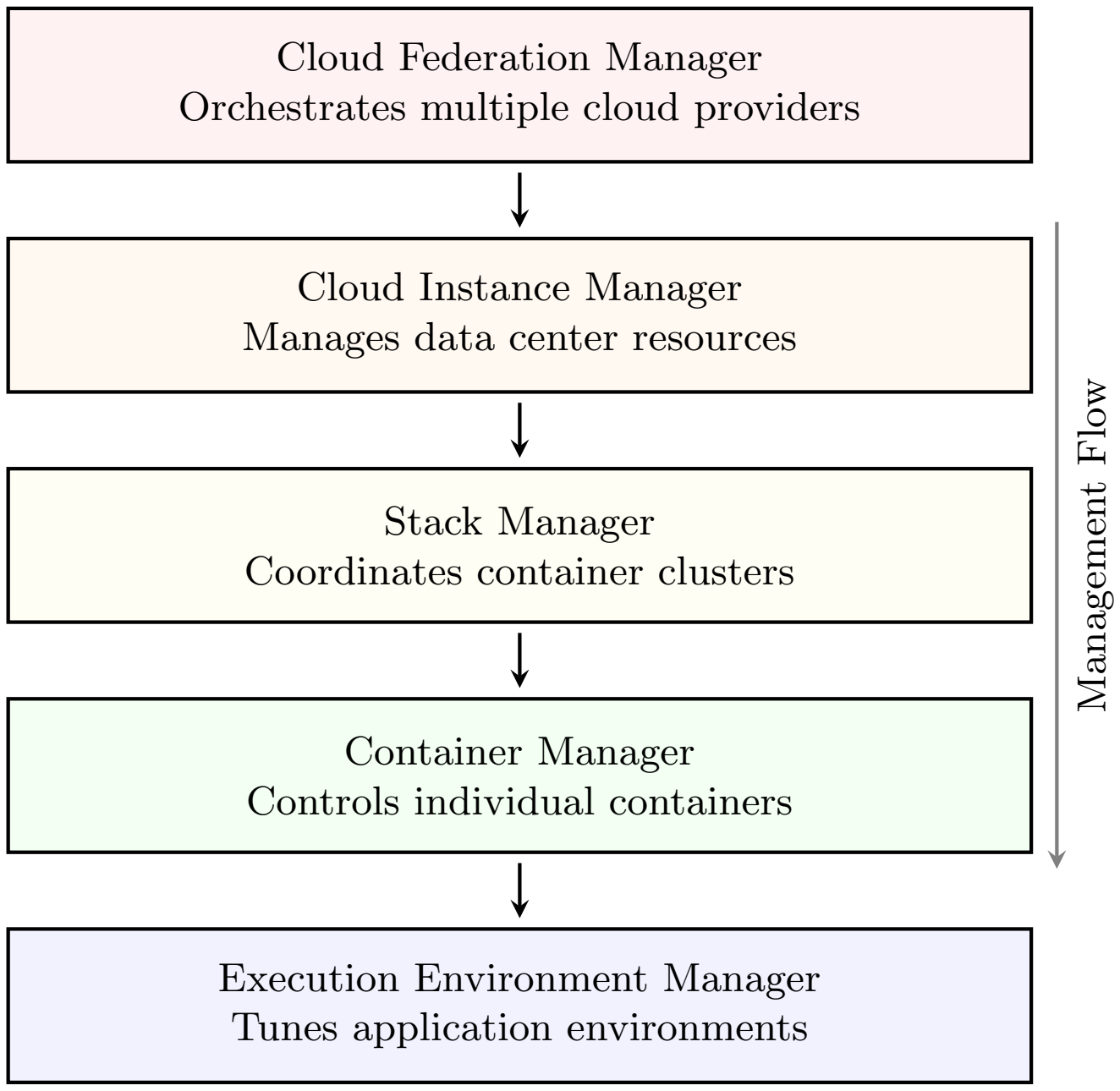

Cloud-SAP follows IBM’s autonomic computing model with a hierarchical design of five abstraction layers, each managed by dedicated autonomic components. This enables coordinated management across the cloud stack. Figure \ref{fig:architecture} illustrates the architecture and relationships between resources and managers.

Each layer implements a full MAPE loop, exposing sensor and effector interfaces to adjacent layers. This hierarchy enables local optimisation with global coordination via orchestrating managers, while maintaining provider agnosticism through standardised interfaces.

\subsection{Managed Resources Hierarchy}

Cloud-SAP defines six resource abstraction levels:

1. \textbf{Application Execution Environment}: Runtime environments (e.g., JVM, .NET CLR, Python) requiring tuning.

2. \textbf{Container}: Isolated units (VMs, containers) ensuring resource boundaries.

3. \textbf{Stack}: Homogeneous container clusters (e.g., web or database groups).

4. \textbf{Service}: Composite applications of multiple stacks.

5. \textbf{Cloud Instance}: Provider-specific infrastructure managing services.

6. \textbf{Cloud Federation}: Interconnected cloud instances via standard protocols.

Lower-layer performance impacts higher-layer QoS (e.g., container CPU affects service response time). These dependencies are managed through hierarchical autonomic control.

\subsection{Autonomic Manager Design}

Each manager implements a MAPE loop with layer-specific adaptations:

\textbf{Monitoring}: Uses provider-specific sensors with aggregation and adaptive intervals based on volatility and policies.

\textbf{Analysis}: Applies statistical and machine learning models, supporting parallel execution based on QoS needs.

\textbf{Planning}: Generates actions considering dependencies, priorities, and cooldown constraints.

\textbf{Execution}: Enforces actions via consistent effectors to ensure stable reconfiguration.

\begin{figure}[htbp]
\centering
\begin{tikzpicture}[
    component/.style={rectangle, draw=black, thick, minimum width=3cm, minimum height=1cm, text centered},
    arrow/.style={-stealth, thick},
    knowledge/.style={rectangle, draw=green!50, thick, minimum width=8cm, minimum height=0.8cm, fill=green!5}
]

\node[component] (monitor) at (0,0) {Monitor};
\node[component] (analyze) at (0,-1.5) {Analyze};
\node[component] (plan) at (0,-3) {Plan};
\node[component] (execute) at (0,-4.5) {Execute};

\node[knowledge] (knowledge) at (0,-6) {Shared Knowledge Base (Policies, Symptoms, History)};

\draw[arrow] (monitor.south) -- (analyze.north);
\draw[arrow] (analyze.south) -- (plan.north);
\draw[arrow] (plan.south) -- (execute.north);
\draw[arrow] (execute.east) -- ++(1,0) |- (monitor.east);

\draw[arrow, dashed] (knowledge.north) -- (execute.south);
\draw[arrow, dashed] (knowledge.north west) -- (plan.south west);
\draw[arrow, dashed] (knowledge.north) -- (analyze.south);
\draw[arrow, dashed] (knowledge.north east) -- (monitor.south east);

\end{tikzpicture}
\caption{Autonomic Manager Control Loop with Knowledge Sharing}
\label{fig:control_loop}
\end{figure}
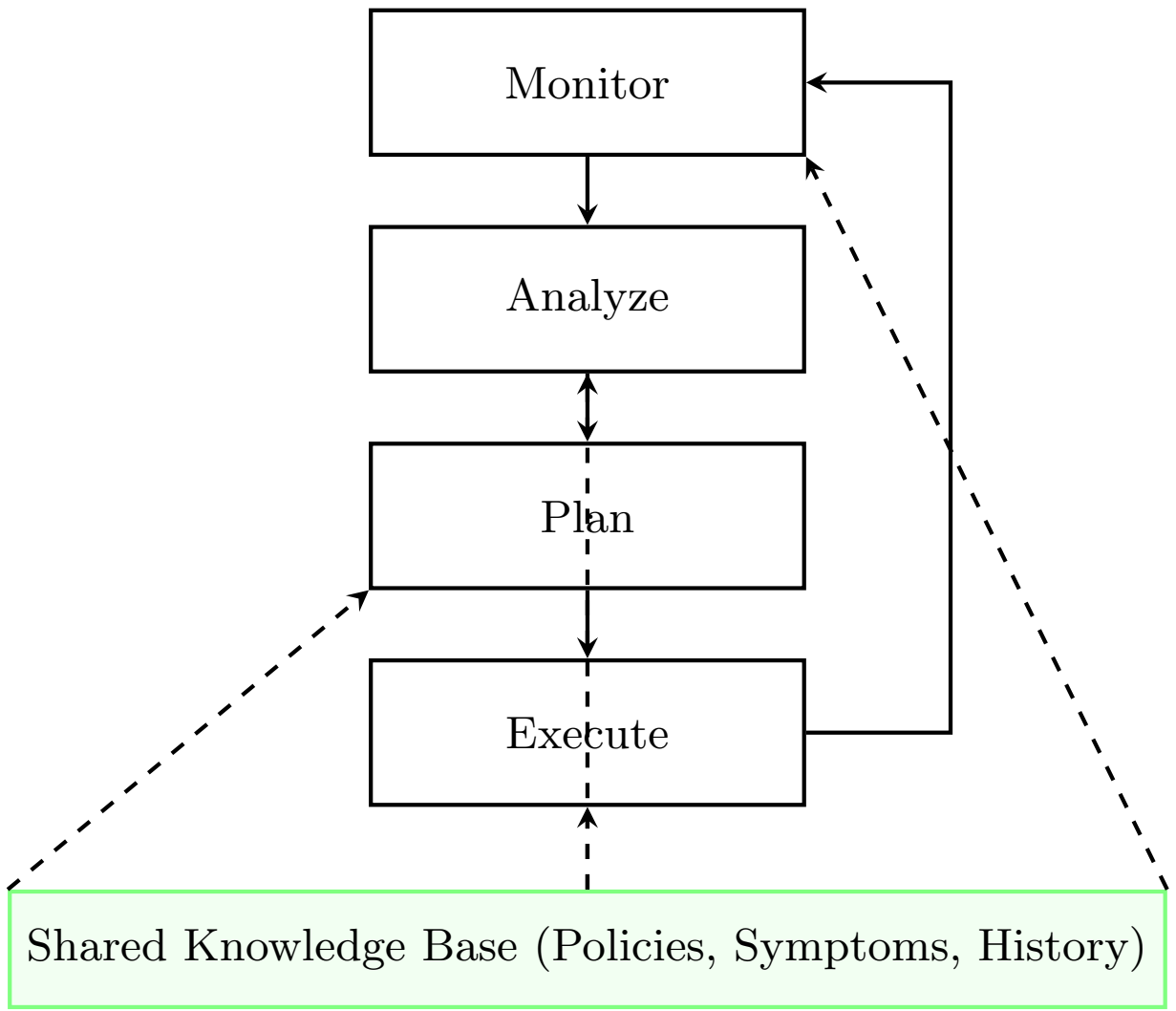

Figure \ref{fig:control_loop} illustrates the MAPE-based autonomic manager, where components share knowledge and learn from historical data for adaptive behaviour.

\subsection{Federation Management}

Cloud-SAP’s cloud federation manager orchestrates resources across multiple providers using two specialized autonomic managers.

1. \textbf{Monitor and Analyse Manager}: Continuously evaluates availability, cost, and performance of federated resources, forecasts demand, and identifies scaling opportunities.

2. \textbf{Plan and Execute Manager}: Uses analytical insights to determine deployment strategies across providers through multi-criteria optimization of cost, performance, and reliability.

The federation manager employs market-based resource allocation models \cite{Buyya2002}, treating cloud instances as economic entities to enable dynamic pricing and efficient resource distribution.

\section{Proof-of-Concept Implementation}
\label{sec:implementation}

\subsection{Implementation Overview}

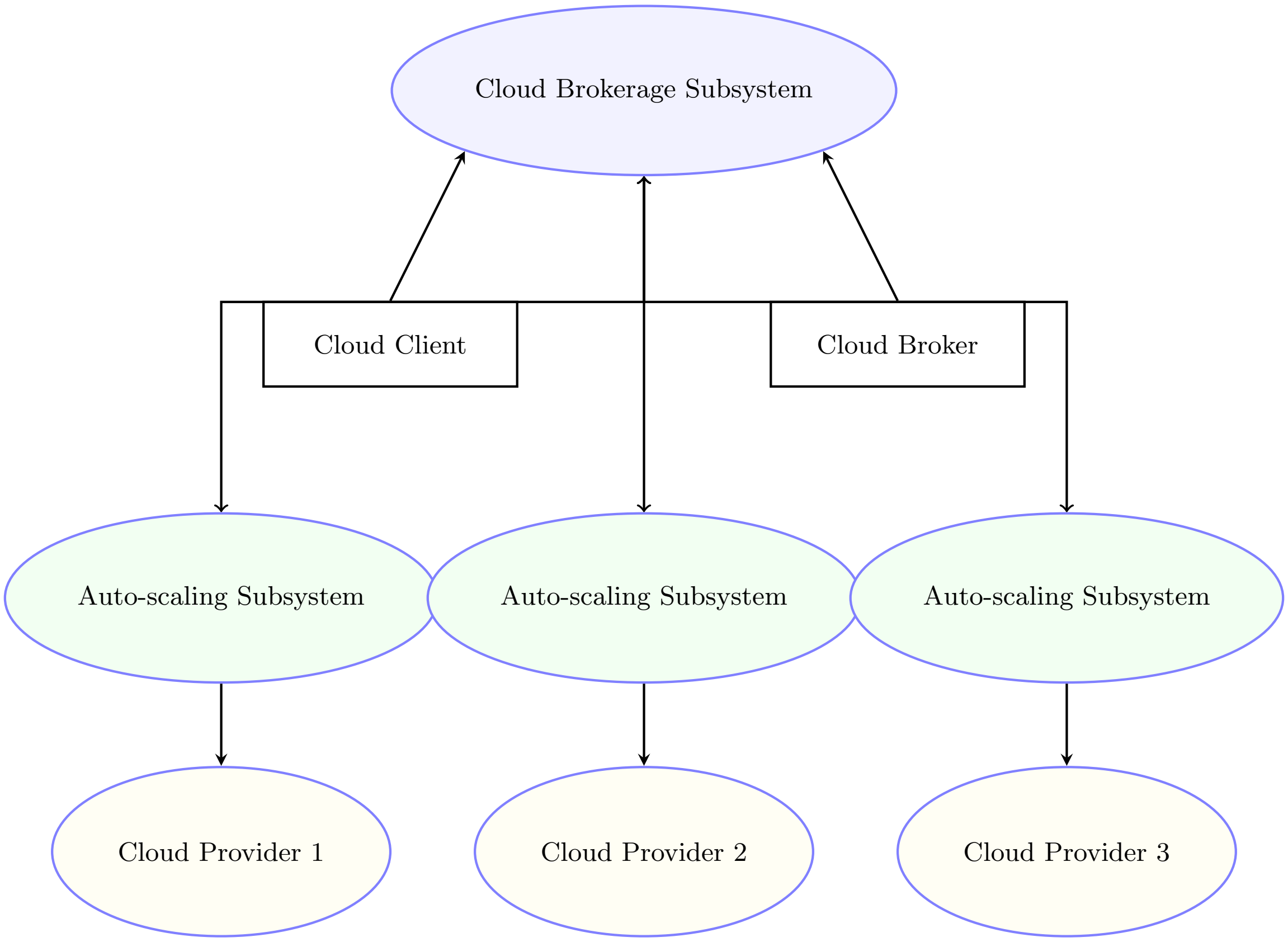
\begin{figure}[h!]
\centering
\begin{tikzpicture}[
    node/.style={rectangle, draw=black, thick, minimum width=3cm, minimum height=1cm, text centered},
    cloud/.style={ellipse, draw=blue!50, thick, minimum width=4cm, minimum height=2cm, text centered},
    arrow/.style={-stealth, thick}
]

\node[cloud, fill=blue!5] (brokerage) at (0,0) {Cloud Brokerage Subsystem};
\node[node] (client) at (-3,-3) {Cloud Client};
\node[node] (broker) at (3,-3) {Cloud Broker};

\node[cloud, fill=green!5] (autoscaling1) at (-5,-6) {Auto-scaling Subsystem};
\node[cloud, fill=green!5] (autoscaling2) at (0,-6) {Auto-scaling Subsystem};
\node[cloud, fill=green!5] (autoscaling3) at (5,-6) {Auto-scaling Subsystem};

\node[cloud, fill=yellow!5] (provider1) at (-5,-9) {Cloud Provider 1};
\node[cloud, fill=yellow!5] (provider2) at (0,-9) {Cloud Provider 2};
\node[cloud, fill=yellow!5] (provider3) at (5,-9) {Cloud Provider 3};

\draw[arrow] (client.north) -- (brokerage.south west);
\draw[arrow] (broker.north) -- (brokerage.south east);
\draw[arrow, <->] (brokerage.south) -- (0,-2.5) -| (autoscaling1.north);
\draw[arrow, <->] (brokerage.south) -- (autoscaling2.north);
\draw[arrow, <->] (brokerage.south) -- (0,-2.5) -| (autoscaling3.north);
\draw[arrow] (autoscaling1.south) -- (provider1.north);
\draw[arrow] (autoscaling2.south) -- (provider2.north);
\draw[arrow] (autoscaling3.south) -- (provider3.north);

\end{tikzpicture}
\caption{Cloud-SAP Implementation Architecture}
\label{fig:implementation}
\end{figure}

A proof-of-concept Cloud-SAP implementation was developed with four autonomic managers: container manager, stack manager, cloud instance manager, and cloud federation manager. The design demonstrates feasibility while remaining extensible for future components. Figure \ref{fig:implementation} illustrates the system deployment architecture.

The cloud manager used is OpenNebula, an extensible platform supporting multiple hypervisors. OpenVZ container virtualization is adopted due to its lightweight nature and ability to dynamically adjust resources. Ruby components enable rapid prototyping.

\subsection{Component Implementation Details}

\textbf{Container Manager}: Enables vertical scaling using OpenVZ user bean counters, adjusting CPU in 30\% increments. It applies threshold-based analysis with configurable bounds and delegates to stack managers when local resources are exhausted.

\textbf{Stack Manager}: Integrates container clusters via the OpenNebula API. It manages horizontal scaling, load balancing, and cluster health monitoring, using Appflow templates for deployment.

\textbf{Cloud Instance Manager}: Acts as a provider proxy, exposing capacity and pricing to federation managers. It performs basic scheduling and participates in resource negotiations.

\textbf{Cloud Federation Manager}: Connects clients and providers via AMQP-based asynchronous messaging, optimizing cost using greedy algorithms based on per-stack pricing.

\subsection{Policy Specification Framework}

Cloud-SAP uses JSON-based policies supporting:
\begin{itemize}
\item \textbf{Threshold policies}: Limits for CPU, memory, and response time
\item \textbf{Composite policies}: Logical combination of conditions
\item \textbf{Temporal policies}: Time-based workload handling
\item \textbf{Cost policies}: Budget and optimization constraints
\end{itemize}

Policies are evaluated at configurable intervals with cooldowns to prevent oscillation and can be inherited or overridden across resource levels.

\section{Experimental Evaluation}
\label{sec:evaluation}

\subsection{Evaluation Methodology}

Cloud-SAP was evaluated against Carina \cite{Carina2014} across: (1) deployment cost minimization in multi-provider setups, (2) auto-scaling in single-provider environments, and (3) cloud bursting in federations.

Experiments used diverse hardware setups to simulate real datacenters. Resource monitoring used mock services generating controlled workloads via polynomial interpolation for repeatability. Each experiment was repeated 10 times and averaged.

\subsection{Deployment Cost Optimization}

This experiment evaluated cost reduction through optimal provider selection. Three providers with different pricing models were tested across five stack types: Java, Ruby, PostgreSQL, Python, and AMQP. Table~\ref{tab:deployment_costs} presents pricing matrices and optimal allocations.

\begin{table}[htbp]
\centering
\caption{Deployment Cost Analysis and Provider Selection}
\label{tab:deployment_costs}
\begin{tabular}{|l|c|c|c|c|}
\hline
\textbf{Stack Type} & \textbf{Provider 1} & \textbf{Provider 2} & \textbf{Provider 3} & \textbf{Selected} \\
\hline
Java & \$150 & \$120 & \$180 & Provider 2 \\
\hline
Ruby & \$220 & \$290 & \$250 & Provider 1 \\
\hline
PostgreSQL & \$320 & \$240 & \$290 & Provider 2 \\
\hline
Python & \$200 & \$260 & \$180 & Provider 3 \\
\hline
AMQP & \$330 & \$390 & \$285 & Provider 3 \\
\hline
\textbf{Total Cost} & \$1220 & \$1300 & \$1185 & \$1080 \\
\hline
\textbf{Savings} & 11.5\% & 16.9\% & 8.9\% & - \\
\hline
\end{tabular}
\end{table}

Cloud-SAP was able to achieve a total deployment cost of \$1080 with a distribution of stacks that was optimal.  Thus, it represents a saving of 16.9\% as compared to the best alternative single-provider scenario. This shows how federation-aware resource assignment can be economically beneficial, especially for heterogeneous applications.

\subsection{Single-Provider Auto-Scaling Efficiency}

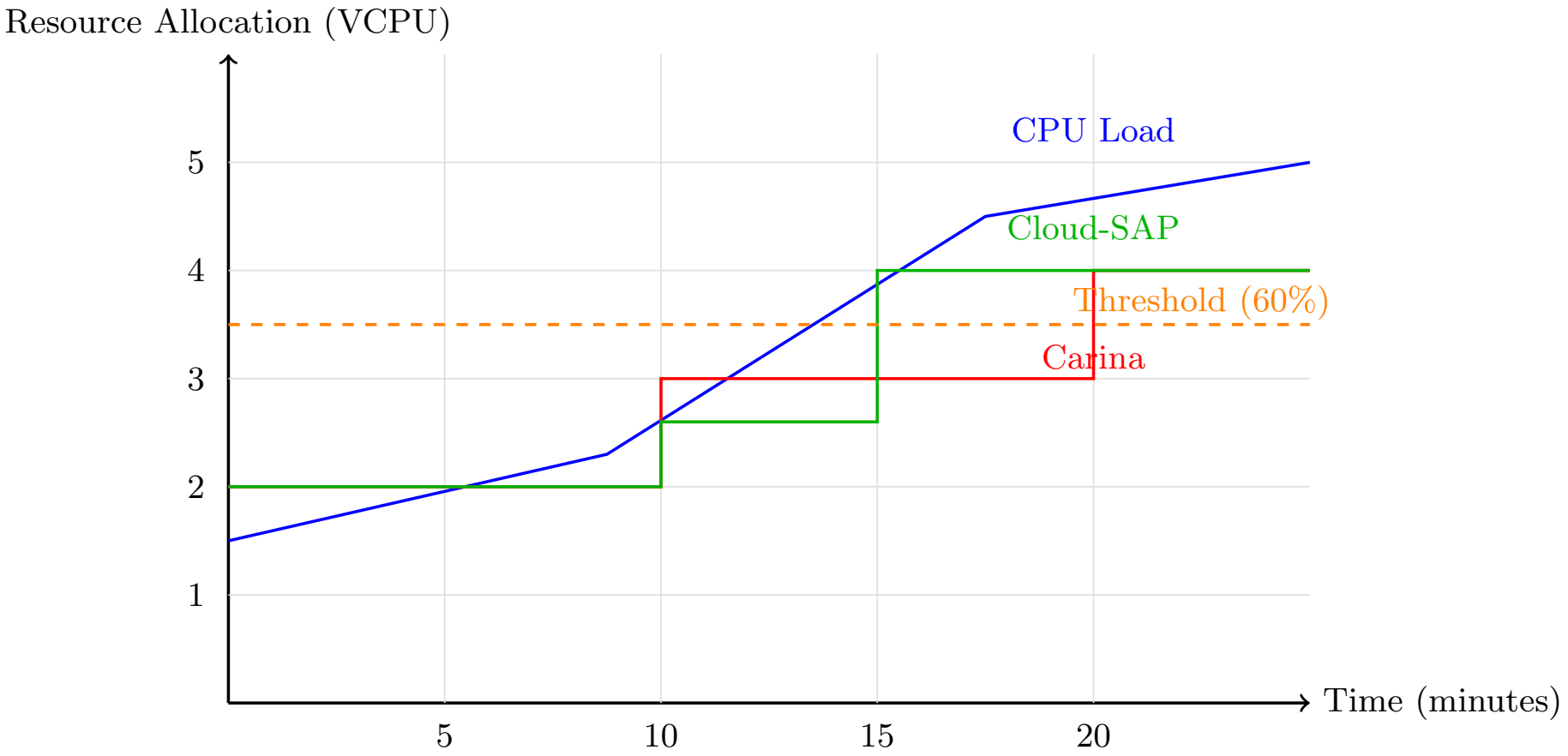
\begin{figure}[!t]
\centering
\resizebox{\columnwidth}{!}{%
\begin{tikzpicture}

\draw[->, thick] (0,0) -- (10,0) node[right] {\footnotesize Time (minutes)};
\draw[->, thick] (0,0) -- (0,6) node[above] {\footnotesize Resource Allocation (VCPU)};

\foreach \x in {2,4,6,8}
  \draw[gray!25] (\x,0) -- (\x,6);
\foreach \y in {1,2,3,4,5}
  \draw[gray!25] (0,\y) -- (10,\y);

\foreach \x/\t in {2/5,4/10,6/15,8/20}
  \node at (\x,-0.3) {\footnotesize \t};
\foreach \y in {1,...,5}
  \node at (-0.3,\y) {\footnotesize \y};

\draw[blue, thick]
  (0,1.5) -- (3.5,2.3) -- (7,4.5) -- (10,5);
\node[blue] at (8,5.3) {\footnotesize CPU Load};

\draw[red, thick]
  (0,2) -- (4,2) -- (4,3) -- (8,3) -- (8,4) -- (10,4);
\node[red] at (8,3.2) {\footnotesize Carina};

\draw[green!70!black, thick]
  (0,2) -- (4,2) -- (4,2.6) -- (6,2.6) -- (6,4) -- (10,4);
\node[green!70!black] at (8,4.4) {\footnotesize Cloud-SAP};

\draw[orange, dashed, thick]
  (0,3.5) -- (10,3.5);
\node[orange] at (9,3.7) {\footnotesize Threshold (60\%)};

\end{tikzpicture}%
}
\caption{Resource Allocation Comparison During Auto-Scaling}
\label{fig:scaling_efficiency}
\end{figure}

The second experiment measured efficiency regarding resource utilisation during workload fluctuations. We deployed a similar Java application stack on both platforms and subjected them to synthetic CPU load patterns mimicking real business cycles. Figure~\ref{fig:scaling_efficiency} compares resource allocation and cost over time.

Cloud-SAP said it employed vertical scaling for better utilisation of resources without performance loss and over-provisioning reduction. Based on cost analysis, Carina incurs 15.3 currency units while Cloud-SAP is at 15.19, giving an approximate savings of 0.7\% despite more aggressive performance maintenance. More importantly, Cloud-SAP was able to perform smoother resource transitions without large jumps in capacity.

\subsection{Cloud Bursting Effectiveness}

The last experiment tested federation capabilities under resource exhaustion conditions. We set the configuration of two cloud providers which have limited resources, but collectively they have sufficient resources. Illustration shows the processing capacity when the workload is beyond a single provider.

\begin{figure}[!t]
\centering
\resizebox{\columnwidth}{!}{%
\begin{tikzpicture}

\draw[->, thick] (0,0) -- (10,0) node[right] {\footnotesize Time (minutes)};
\draw[->, thick] (0,0) -- (0,6) node[above] {\footnotesize Resource Allocation (VCPU)};

\foreach \x in {2,4,6,8}
  \draw[gray!25] (\x,0) -- (\x,6);
\foreach \y in {1,2,3,4,5}
  \draw[gray!25] (0,\y) -- (10,\y);

\foreach \x/\t in {2/5,4/10,6/15,8/20}
  \node at (\x,-0.3) {\footnotesize \t};
\foreach \y in {1,...,5}
  \node at (-0.3,\y) {\footnotesize \y};

\draw[blue, thick]
  (0,1.5) -- (3.5,2.3) -- (7,4.5) -- (10,5);
\node[blue] at (8,5.3) {\footnotesize CPU Load};

\draw[red, thick]
  (0,2) -- (4,2) -- (4,3) -- (8,3) -- (8,4) -- (10,4);
\node[red] at (8,3.2) {\footnotesize Carina};

\draw[green!70!black, thick]
  (0,2) -- (4,2) -- (4,2.6) -- (6,2.6) -- (6,4) -- (10,4);
\node[green!70!black] at (8,4.4) {\footnotesize Cloud-SAP};

\draw[orange, dashed, thick]
  (0,3.5) -- (10,3.5);
\node[orange] at (9,3.7) {\footnotesize Threshold (60\%)};

\end{tikzpicture}%
}
\caption{Resource Allocation Comparison During Cloud Bursting}
\label{fig:cloud_bursting}
\end{figure}
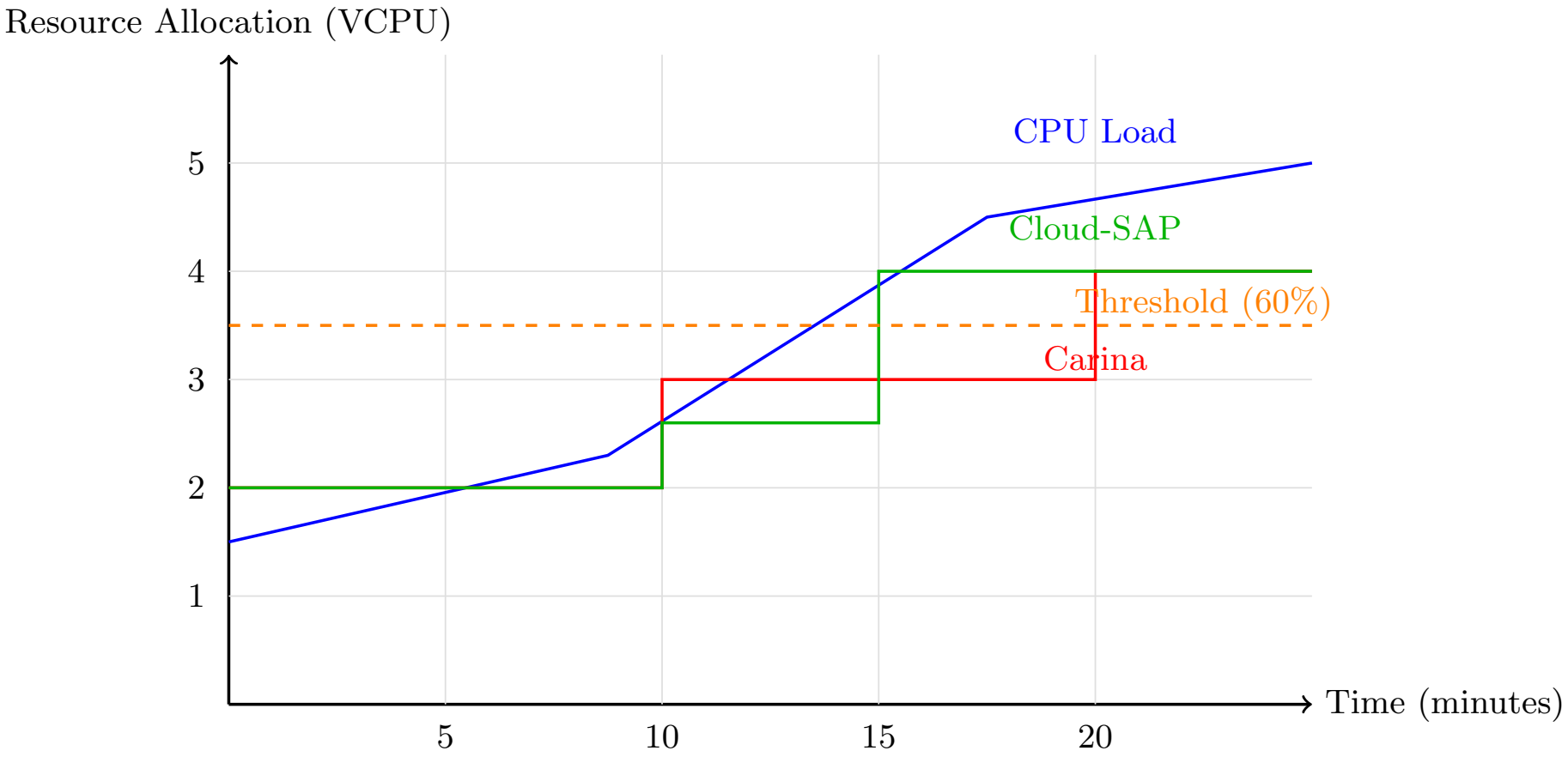

Cloud-SAP achieved 283 transactions/second through vertical scaling and cloud bursting, while Carina reached 180 transactions/second due to single-provider limits. The 57\% capacity gain highlights the importance of federation for handling dynamic workloads.

\section{Conclusion and Future Work}
\label{sec:conclusion}

Cloud-SAP efficiently manages multi-provider cloud resources using a hierarchical autonomic architecture spanning five abstraction layers. It enables coordinated vertical and horizontal scaling with federation awareness, addressing key limitations of existing platforms.

Experimental results show a 16.9\% reduction in multi-provider deployment costs, improved resource utilization via vertical scaling, and a 57\% capacity increase through cloud bursting, validating the approach for enterprise deployments.

Future work includes enhancing prediction accuracy using machine learning models \cite{Islam2012}, incorporating economic optimization with cost-aware policies and dynamic pricing, and leveraging emerging standards (OCCI, CIMI) for improved interoperability. Further evaluation using enterprise benchmarks such as SPECweb and TPC-C is also planned.

This architecture provides a foundation for next-generation cloud platforms, where hierarchical and self-adaptive frameworks are essential for ensuring QoS and cost efficiency in hybrid and multi-cloud environments.

\end{document}